\documentclass[pteplogo]{ptephy_v2}

\preprintnumber{XXXX-XXXX} 
\usepackage{hyperref}
\usepackage{tikz}
\usepackage{graphicx}
\usepackage{bm}
\usepackage{dcolumn}
\usepackage{subcaption}

\usepackage{amsmath} 

\newcommand{\nbar}{{\bar{n}}}
\newcommand{\nnbar}{{n\text{--}\nbar}}
\newcommand{\ann}{\text{(ann)}}
\begin{document}

\title{Neutron--antineutron oscillations in storage bottles under gravity}

\author[1,2,*]{Hiroyuki Fujioka}
\author[3,4]{Takashi Higuchi}

\affil[1]{Department of Physics, Institute of Science Tokyo,
2-12-1 Ookayama, Meguro, Tokyo 152-8551, Japan
\email{fujioka@phys.sci.isct.ac.jp}}

\affil[2]{Future Intelligence Visionary Initiative,
Institute of Science Tokyo,
2-12-1 Ookayama, Meguro, Tokyo 152-8551, Japan}

\affil[3]{Institute for Integrated Radiation and Nuclear Science,
Kyoto University, 2 Asashiro-nishi, Kumatori-cho,
Osaka 590-0494, Japan}

\affil[4]{Research Center for Nuclear Physics,
The University of Osaka, 10-1 Mihogaoka,
Ibaraki, Osaka 567-0047, Japan}




\begin{abstract}%
We study neutron--antineutron oscillations of ultracold neutrons stored under gravity in a semiclassical model. For a stationary bottle made of a single homogeneous material, assuming specular reflections and neutron speeds below both the neutron and antineutron critical velocities, we derive an upper bound $4\tau_0/\tau_\nnbar^2$ on the time-averaged annihilation rate per neutron, independent of bottle shape. Here, $\tau_\nnbar$ is the oscillation time and $\tau_0$ is the limiting antineutron annihilation time for reflections from a horizontal floor at vanishing normal speed. For these reflections, the bound is approached at long times when the neutron and antineutron phases are matched.
\end{abstract}

\subjectindex{C08, C12, H02}

\maketitle

\section{Introduction}
Observing neutron--antineutron oscillations would provide direct evidence for baryon-number violation, one of the Sakharov conditions for baryogenesis~\cite{Phillips2016-ll}.
In the transition $n\to\bar{n}$, the baryon number $\mathcal{B}$ changes from $+1$ to $-1$ while the lepton number $\mathcal{L}$ remains unchanged, so that $\Delta(\mathcal{B}-\mathcal{L})=-2$.
One way to search for this transition is to store ultracold neutrons (UCNs) in a storage bottle and search for antineutron annihilation on its walls~\cite{Chetyrkin1981-wk,Golub1989-qu,Yoshiki1992-eh,Ignatovich2003-om,Kerbikov2004,Serebrov2016-jf,Shima2025-ie}.

Yoshiki and Golub~\cite{Yoshiki1992-eh} calculated the cumulative antineutron annihilation probability for UCNs stored in a spherical bottle without gravity and in a vertical cylindrical bottle under gravity.
For the spherical geometry without gravity, Ignatovich~\cite{Ignatovich2003-om} examined how wall absorption and the relative neutron--antineutron phase affect the time evolution of the antineutron amplitude over successive reflections.
Serebrov et al.~\cite{Serebrov2016-jf} simulated UCN trajectories under gravity in a vertical cylindrical trap for an experiment proposed for a WWR-M research reactor, and estimated its sensitivity for different trap radii and models of antineutron reflection.

In our previous work~\cite{Fujioka2026-qp}, we used a one-dimensional model to show how the antineutron reflectivity and the relative phase acquired by the neutron and antineutron components upon reflection determine the annihilation rate.
In this article, we extend the model to two- and three-dimensional motion under gravity and derive an upper bound on the time-averaged annihilation rate for arbitrary bottle shapes.

This paper is organized as follows.
In Sec.~\ref{sec2}, we consider UCNs bouncing on a horizontal floor under gravity.
We derive the antineutron appearance probability and determine the long-time behaviour of the cumulative annihilation probability.
In Sec.~\ref{sec3}, we derive an upper bound on the time-averaged annihilation rate that holds for every $t>0$ in a stationary storage bottle of arbitrary shape.
We summarize our conclusions in Sec.~\ref{sec4}.

\section{Neutron--antineutron oscillations of UCNs bouncing on a horizontal floor}\label{sec2}
\begin{figure}[tbp]
  \centering
  \resizebox{0.8\linewidth}{!}{
\ifdefined\tikzpicture
  \let\finishballisticfigure\relax
\else
  \documentclass[tikz,border=5pt]{standalone}
  \def\finishballisticfigure{\end{document}}
  \begin{document}
\fi
\begin{tikzpicture}[
  x=1.55cm, y=1.8cm, font=\small, >=latex,
  surface/.style={draw=black!80, line width=0.7pt},
  trajectory/.style={draw=blue!48!teal!80!black, line width=1.05pt}
]
  \fill[black!12] (0.25,-0.10) rectangle (6.38,0);
  \draw[surface] (0.25,0) -- (6.38,0);
  \begin{scope}
    \clip (0.25,-0.02) rectangle (6.38,1.04);
    \foreach \a in {0,2,4,6}{
      \draw[trajectory] ({\a-1},0) parabola bend (\a,1) ({\a+1},0);
    }
  \end{scope}

  \draw[<->,thin] (2,0.012) -- (2,0.988)
    node[midway,left,inner sep=3pt] {$h$};
  \draw[->,semithick] (2,1) -- (2.69,1)
    node[midway,above,inner sep=2pt] {$v_\parallel$};
  \draw[->,semithick] (4,0.69) -- (4,0.27)
    node[midway,right,inner sep=3pt] {$g$};

  \node[below,inner sep=2.5pt] at (1,-0.10) {$t=0$};
  \node[below,inner sep=2.5pt] at (3,-0.10) {$t=T$};
  \node[below,inner sep=2.5pt] at (5.24,-0.10) {Reflecting floor};
\end{tikzpicture}
\finishballisticfigure}
  \caption{Ballistic trajectory of an ultracold neutron undergoing specular, elastic reflections from a horizontal floor. The height $h$ is measured from the floor to the upper turning point of the trajectory. The horizontal speed is $v_\parallel$ and the gravitational acceleration is $g$.}
  \label{fig:ballistic-trajectory}
\end{figure}
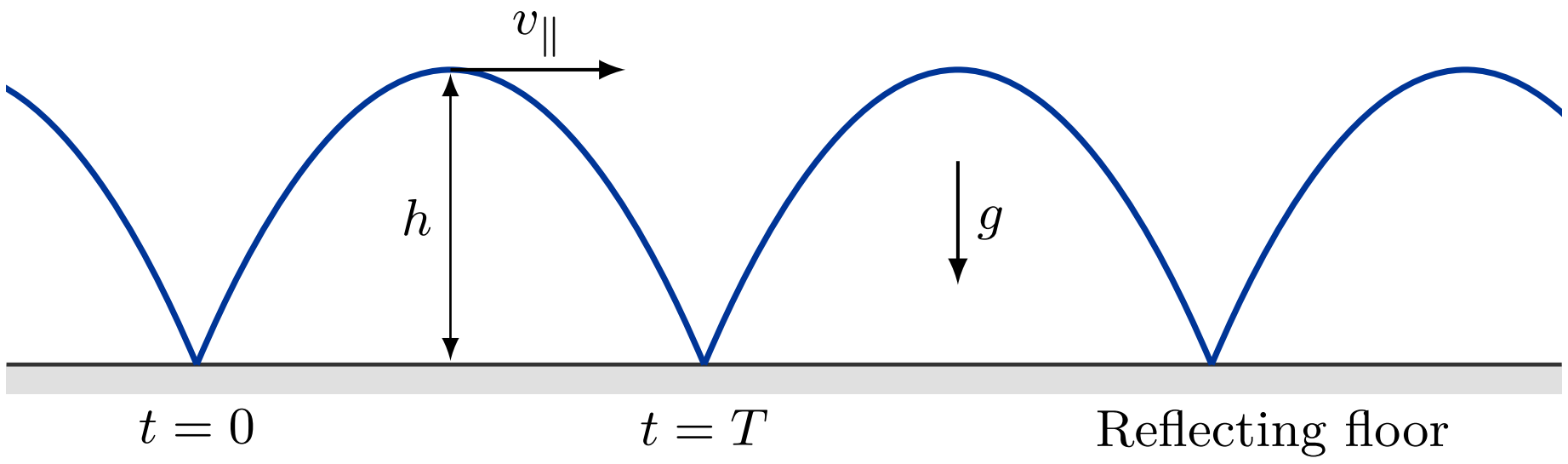

We define the floor to be perpendicular to gravity, to extend infinitely in the horizontal direction, and to consist of a medium with pseudopotentials $U_n>0$ and $U_{\bar n}=V_0-iW_0$ for neutrons and antineutrons, respectively, where $V_0,\ W_0>0$.
Let $v_\perp$ denote the incident normal speed at the floor.
For specular, elastic reflections, $v_\perp$ is the same at every bounce.
The time $T$ between successive reflections and the maximum height $h$ above the floor (Fig.~\ref{fig:ballistic-trajectory}) are then
\begin{equation}
  T=\frac{2v_\perp}{g}, \qquad h=\frac{v_\perp^2}{2g}.
\end{equation}
Since the horizontal and vertical motions are independent, neither the flight time nor the reflection amplitudes depend on the horizontal speed $v_\parallel$.

We apply the one-dimensional treatment of Ref.~\cite{Fujioka2026-qp} to successive reflections from the floor.
In the semiclassical description adopted here, the gravitational phase accumulated during a flight is common to the neutron and antineutron components. 
The reflection amplitudes are evaluated at the vertical kinetic energy at the floor, $E_\perp\equiv mv_\perp^2/2=mgh$, where $m$ is the neutron mass. With
\begin{equation}
  k\equiv\frac{mv_\perp}{\hbar}, \qquad
  k'\equiv\frac{\sqrt{2m(E_\perp-U_n)}}{\hbar}, \qquad
  k''\equiv\frac{\sqrt{2m(E_\perp-U_{\nbar})}}{\hbar},
\end{equation}
the reflection amplitudes are
\begin{align}
    r_n\equiv\frac{k-k'}{k+k'}, \qquad
    r_{\nbar}\equiv\frac{k-k''}{k+k''}.
\end{align}
Since we ignore neutron absorption, the absolute value of the reflection amplitude of neutrons with $0<E_\perp<U_n$ is $|r_n|=1$, whereas for antineutrons it is $R_{\nbar}\equiv|r_{\nbar}|<1$ due to annihilation.
Writing $r_n=e^{i\varphi_n}$ and
$r_{\nbar}=R_{\nbar} e^{i\varphi_{\nbar}}$, we define
\begin{equation}
  \Delta\varphi\equiv\varphi_{\nbar}-\varphi_n, \qquad
  \tilde{R}\equiv\frac{r_{\nbar}}{r_n}=R_{\nbar} e^{i\Delta\varphi}.
\end{equation}

For a fixed spin state, the residual magnetic field $B$ shifts the neutron and antineutron energies by $-\Delta E$ and $+\Delta E$, respectively.
Here $|\Delta E|=|\mu_n B|$, where $\mu_n$ is the neutron magnetic moment.
Under the quasi-free condition ($|\Delta E|t\ll\hbar$), the antineutron appearance probability in free space approaches $P_{\nbar}(t)\approx t^2/\tau_{\nnbar}^2$, where $\tau_{\nnbar}$ is the neutron--antineutron oscillation time.

We choose a floor reflection as the time origin and take the state immediately after that reflection to be a pure neutron.
We neglect neutron depletion and set $|\psi_n(t)|=1$, as in Ref.~\cite{Fujioka2026-qp}.
Solving the Schr\"{o}dinger equation in this approximation, we obtain the antineutron appearance probability just before the $N$-th subsequent reflection, at $t=NT$:
\begin{align}
  P_{\nbar}(NT)\approx\frac{T^2}{\tau_\nnbar^2}\left|\frac{e^{2i\Delta E\,NT/\hbar} -\tilde{R}^N}{e^{2i\Delta E\,T/\hbar}-\tilde{R}}\right|^2,
\end{align}
under the quasi-free condition $|\Delta E|T\ll\hbar$ for each flight between reflections, rather than $|\Delta E|t\ll\hbar$ for the total elapsed time.
The long-time limits below are taken within this approximation.
In the limit $N\to \infty$, as $\tilde{R}^N\to 0$, it tends to
\begin{align}
  P_{\nbar}(\infty)=\frac{T^2}{\tau_\nnbar^2}\frac{1}{|e^{2i\Delta E\,T/\hbar}-\tilde{R}|^2}.\label{eq:P_nbar_infty}    
\end{align}
Then, the cumulative annihilation probability (referred to as the ``annihilation rate'' in Ref.~\cite{Fujioka2026-qp}) $P^\ann(t=NT)$ is expressed as
\begin{align}
  P^\ann(NT)\equiv\sum_{j=1}^N (1-R_{\nbar}^2)P_{\nbar}(jT)\xrightarrow{N\to \infty}\frac{NT^2}{\tau_\nnbar^2}\frac{1-R_\nbar^2}{|e^{2i\Delta E\,T/\hbar}-\tilde{R}|^2}+\text{const.}\label{eq:P_ann_NT}  
\end{align}
The period-averaged annihilation rate is
\begin{align}
    \frac{\Delta P^\ann(NT)}{T}&\equiv \frac{P^\ann(NT)-P^\ann\bigl((N-1)T\bigr)}{T}=\frac{(1-R_\nbar^2)P_\nbar(NT)}{T}\nonumber\\
    &\xrightarrow{N\to \infty} \frac{T}{\tau_\nnbar^2}\frac{1-R_\nbar^2}{|e^{2i\Delta E\,T/\hbar}-\tilde{R}|^2}.\label{eq:period_averaged_P_ann}
\end{align}
Replacing $N$ with $t/T$ smooths out the discrete jumps occurring at intervals of $T$, yielding the following linear approximation for large $t$:
\begin{align}
    P^\ann(t)\approx \frac{T}{\tau_\nnbar^2}\frac{1-R_\nbar^2}{|e^{2i\Delta E\,T/\hbar}-\tilde{R}|^2}t+\text{const.}\label{eq:P_ann_approx}
\end{align}
As $R_\nbar$, $\tilde{R}=r_{\nbar}/r_n=R_\nbar e^{i\Delta\varphi}$, and $T$ depend on $v_\perp$, we rewrite this expression in terms of $v_\perp$ in the following sections.

\subsection{Reflection coefficients}\label{sec:reflection_coefficients}
Let us expand
\begin{align}
  r_{\nbar}=\frac{k-k''}{k+k''}=\frac{\sqrt{E_\perp}-\sqrt{E_\perp-(V_0-iW_0)}}{\sqrt{E_\perp}+\sqrt{E_\perp-(V_0-iW_0)}}
\end{align}
in powers of $v_\perp$. Defining $z\equiv \sqrt{E_\perp/(V_0-iW_0)}=\sqrt{m/\{2(V_0-iW_0)\}}v_\perp$ and $\theta\equiv\arcsin z$, we obtain
\begin{align}
  r_\nbar=\frac{\sin\theta-i\cos\theta}{\sin\theta+i\cos\theta}=-\exp(2i\theta)=-\exp(2i\arcsin z).
\end{align}
In the weak-absorption limit $W_0\ll V_0$, we use
\begin{align}
  z\approx \left(1+\frac{i}{2}\frac{W_0}{V_0}\right)\frac{v_\perp}{v_{c,\nbar}}
\end{align}
with $v_{c,\nbar}\equiv \sqrt{2V_0/m}$ to obtain
\begin{align}
  -\ln R_\nbar^2&=4\operatorname{Im}\arcsin z\label{eq:lnR_nbar_exact}\\
&\approx \frac{2W_0}{V_0}\frac{v_\perp}{v_{c,\nbar}}+\mathcal{O}\left(\left(\frac{v_\perp}{v_{c,\nbar}}\right)^3\right)\label{eq:lnR_nbar2},\\
\varphi_\nbar&=-\pi+2\operatorname{Re}\arcsin z\\
&\approx -\pi+2\frac{v_\perp}{v_{c,\nbar}}+\mathcal{O}\left(\left(\frac{v_\perp}{v_{c,\nbar}}\right)^3\right).\label{eq:varphi_nbar}
\end{align}
Here, we neglect terms of order $(W_0/V_0)^2$ and higher. Similarly, we obtain
\begin{align}
  \varphi_n=-\pi+2\frac{v_\perp}{v_{c,n}}+\mathcal{O}\left(\left(\frac{v_\perp}{v_{c,n}}\right)^3\right),\label{eq:varphi_n}
\end{align}
where $v_{c,n}\equiv\sqrt{2U_n/m}$ is the critical velocity.

In Ref.~\cite{Fujioka2026-qp}, we concluded that a small $|\Delta\varphi|$ is favourable for enhancing the cumulative annihilation probability and found numerically that this condition
is met when $U_n\approx\operatorname{Re}U_{\nbar}$.
Neglecting terms of order $(W_0/V_0)^2$ and higher, we find from Eqs.~\eqref{eq:varphi_nbar} and \eqref{eq:varphi_n} that $\Delta\varphi$ vanishes through second order in $v_\perp$ when $v_{c,n}=v_{c,\nbar}$, or equivalently, $U_n=V_0=\operatorname{Re}U_{\nbar}$.

\begin{figure}[tbp]
  \centering
  \begin{subfigure}[t]{0.48\textwidth}
    \centering
    \includegraphics[width=\linewidth]
      {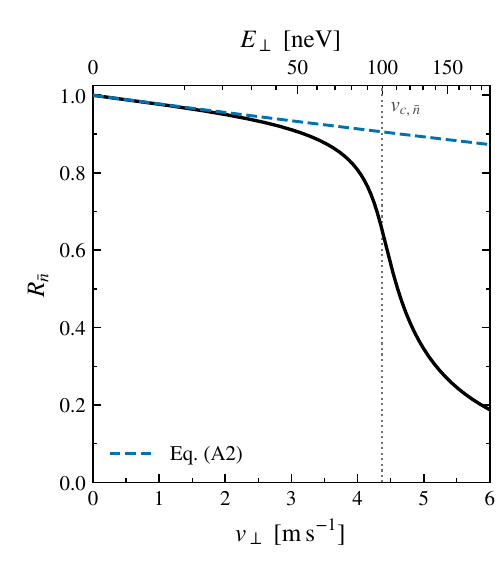}
    \caption{Reflection-amplitude modulus $R_{\bar n}$.}
    \label{fig:reflection-vperp}
  \end{subfigure}\hfill
  \begin{subfigure}[t]{0.48\textwidth}
    \centering
    \includegraphics[width=\linewidth]
      {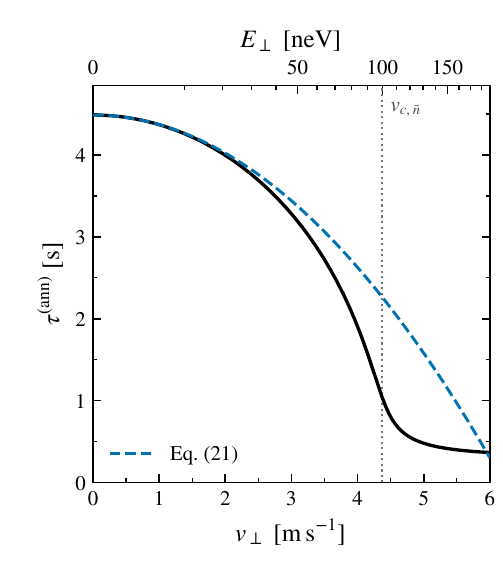}
    \caption{Effective annihilation time
      $\tau^{(\mathrm{ann})}$.}
    \label{fig:tau-vperp}
  \end{subfigure}
  \caption{Antineutron reflection and annihilation for $U_{\bar n}=(100-10i)\,\mathrm{neV}$. Solid curves show the exact results, and dashed curves show the expressions associated with Eqs.~(A2) and (21) in panels (a) and (b), respectively. The upper horizontal axes show the corresponding normal kinetic energy, $E_\perp=mv_\perp^2/2$. Vertical dotted lines indicate $v_{c,\bar n}=\sqrt{2V_0/m}$.}
  \label{fig:reflection-tau}
\end{figure}

\subsection{Effective annihilation time in the storage bottle}\label{sec:effective_annihilation_time}

Although annihilation can occur only at the periodic collisions with the floor, we introduce an effective annihilation time $\tau^\ann$ by equating the survival probability over one reflection interval in a continuous exponential description to the survival probability at a single reflection:
\begin{align}
  \exp\left(-\frac{T}{\tau^\ann}\right)=R_\nbar^2,
  \qquad
  \tau^{\ann}\equiv-\frac{T}{\ln R_\nbar^2}.\label{eq:tau_ann}
\end{align}
Its zero-velocity limit $\tau_0$ is
\begin{align}
  \tau_0 \equiv \lim_{v_\perp\to 0} \tau^\ann=\lim_{v_\perp\to 0}\frac{2v_\perp/g}{4\operatorname{Im}\sqrt{m/(2U_\nbar)}v_\perp}=\frac{1}{2g\operatorname{Im}\sqrt{m/(2U_\nbar)}}.\label{eq:tau0_def}
\end{align}
Here, the limit $v_\perp\to0$ is taken within the present semiclassical model.
At sufficiently low vertical energies, gravitational quantum states must be taken into account.
To examine the dependence on the incident normal speed, we expand $\arcsin z=z+z^3/6+\mathcal{O}(z^5)$ in Eq.~\eqref{eq:lnR_nbar_exact}.
Substituting this expansion into Eq.~\eqref{eq:tau_ann}, we obtain
\begin{align}
  \tau^\ann=\tau_0\left[1-\frac{m(|U_\nbar|+2V_0)}{12|U_\nbar|^2}v_\perp^2+\mathcal{O}\left(\left(\frac{v_\perp}{v_{c,\nbar}}\right)^4\right)\right].
\end{align}
In the weak-absorption limit, it reduces to 
\begin{align}
  \tau^\ann \approx \tau_0\left[1-\frac{1}{2}\left(\frac{v_\perp}{v_{c,\nbar}}\right)^2\right]\label{eq:tau_ann_quadratic}.
\end{align}
Thus, $\tau^\ann$ approaches $\tau_0$ quadratically from below as $v_\perp\to0$.
The upper bound $\tau^\ann \le\tau_0$ holds throughout $0<v_\perp\le v_{c,\nbar}$, as follows from Eq.~\eqref{eq:ineq_Rv}:
\begin{align}
  \tau^\ann\leq \frac{g\tau_0 T}{2v_\perp}=\tau_0.\label{eq:tau_ann_leq_tau_0}
\end{align}

For $v_\perp\ll v_{c,\nbar}$ and $W_0\ll V_0$, the annihilation probability per reflection, $1-R_\nbar^2$, is small.
Using $-\ln R_\nbar^2\approx 1-R_\nbar^2$ to leading order, we obtain
\begin{align}
    \tau^\ann
    \approx \frac{T}{1-R_{\nbar}^2}
    \approx \frac{V_0}{W_0}\frac{v_{c,\nbar}}{g}
    = \frac{\sqrt{2}}{g\sqrt{m}}\frac{V_0^{3/2}}{W_0}\equiv \tau_{0,\text{approx}}.\label{eq:tau_ann_approx}
\end{align}

This approximation agrees with Eq.~(8) of Ref.~\cite{Nesvizhevsky2019-vw}.
It is independent of $v_\perp$ and, for a fixed gravitational acceleration $g$, is determined solely by the antineutron pseudopotential of the floor material.
The low-velocity limit without assuming $W_0\ll V_0$ is given in Eq.~\eqref{eq:tau0_def}.

Figure~\ref{fig:reflection-tau} shows the dependence of $R_{\bar n}$ and $\tau^{(\mathrm{ann})}$ on the incident normal speed $v_\perp$ for $U_{\bar n}=(100-10i)\,\mathrm{neV}$.
The quadratic approximation in Eq.~\eqref{eq:tau_ann_quadratic} describes $\tau^{(\mathrm{ann})}$ well at low normal speeds.

\begin{table}[tbp]
  \centering
  \caption{Mass densities, free antineutron--nucleus scattering lengths, pseudopotentials, and annihilation times for ten elements. The scattering lengths are evaluated using the parametrization of Ref.~\cite{Batty2001-hh}.
  }\label{table:annihilation_times}
  \begingroup
  \setlength{\tabcolsep}{10pt}
  \begin{tabular}{
    c
    D{.}{.}{2.3}
    l
    l
    D{.}{.}{1.2}
    D{.}{.}{1.2}
    D{.}{.}{1.3}
  }
  \hline\hline
    Element
      & \multicolumn{1}{c}{$\rho$}
      & \multicolumn{1}{c}{$a_{\bar n A}$}
      & \multicolumn{1}{c}{$U_{\bar n}$}
      & \multicolumn{1}{c}{$\tau_0$}
      & \multicolumn{1}{c}{$\tau_{0,\text{approx}}$}
      & \multicolumn{1}{c}{$\tau_0/\sqrt{\rho}$} \\
      & \multicolumn{1}{c}{[$\mathrm{g\,cm^{-3}}$]}
      & \multicolumn{1}{c}{[fm]}
      & \multicolumn{1}{c}{[neV]}
      & \multicolumn{1}{c}{[s]}
      & \multicolumn{1}{c}{[s]}
      & \multicolumn{1}{c}{[$\mathrm{s\,cm^{3/2}\,g^{-1/2}}$]} \\
    \hline
    C  &  2.260 & $3.3-1.0i$ & $107-32i$ & 1.62 & 1.54 & 1.079 \\
    Mg &  1.738 & $4.2-1.0i$ & $\phantom{0}48-12i$ & 1.34 & 1.29 & 1.014 \\
    Si &  2.329 & $4.3-1.0i$ & $\phantom{0}59-13i$ & 1.53 & 1.48 & 1.003 \\
    Ni &  8.908 & $5.5-1.0i$ & $132-24i$ & 2.86 & 2.80 & 0.959 \\
    Cu &  8.960 & $5.6-1.0i$ & $126-22i$ & 2.86 & 2.80 & 0.955 \\
    Zr &  6.520 & $6.3-1.0i$ & $\phantom{0}71-11i$ & 2.39 & 2.36 & 0.937 \\
    Mo & 10.280 & $6.4-1.0i$ & $108-17i$ & 3.00 & 2.95 & 0.935 \\
    W  & 19.250 & $7.8-1.0i$ & $129-17i$ & 3.98 & 3.94 & 0.908 \\
    Pb & 11.340 & $8.1-1.0i$ & $\phantom{0}70-8.6i$ & 3.04 & 3.01 & 0.903 \\
    Bi &  9.780 & $8.1-1.0i$ & $\phantom{0}60-7.4i$ & 2.82 & 2.80 & 0.903 \\
    \hline\hline
  \end{tabular}
  \endgroup
\end{table}

Table~\ref{table:annihilation_times} lists the antineutron lifetimes $\tau_0$ (Eq.~\eqref{eq:tau0_def}) and $\tau_{0,\text{approx}}$ (Eq.~\eqref{eq:tau_ann_approx}) for ten elements, for comparison with Table~I of Ref.~\cite{Nesvizhevsky2019-vw}.
The antineutron pseudopotentials are calculated as
\begin{align}
    U_\nbar
    =\frac{2\pi\hbar^2}{m}\mathcal{N} b_{\nbar A}
    =\frac{2\pi\hbar^2}{m}\mathcal{N}\frac{A+1}{A}a_{\nbar A},
\end{align}
where $m$ is the neutron mass, $\mathcal{N}$ is the atomic number density, $A$ is the mass number, and $a_{\nbar A}$ and $b_{\nbar A}$ are the free and bound antineutron--nucleus scattering lengths, respectively.
For $a_{\nbar A}$, we adopt the central values of the parametrization for antiproton--nucleus strong-interaction scattering lengths~\cite{Batty2001-hh}.
We assume that it also applies to antineutron--nucleus scattering lengths because the authors of Ref.~\cite{Batty2001-hh} used the underlying optical potential proportional to the nucleon density $\rho(r)$:
\begin{align}
  a_{\nbar A}=\left(1.54A^{0.311}-1.00i\right)\,\mathrm{fm}.\label{a_nbarA}
\end{align}
The same quantities are compiled in Table~I of Ref.~\cite{Nesvizhevsky2019-vw}, but we find that, except for carbon, the listed real parts of the scattering lengths are inconsistent with Eq.~(6) of that reference.

We find that the approximate antineutron lifetime $\tau_{0,\text{approx}}$ agrees with $\tau_0$ within $3.5\%$ for all elements considered other than carbon, for which the relative difference is approximately $5.2\%$. Using Eq.~\eqref{a_nbarA}, we obtain
\begin{align}
  \tau_{0,\text{approx}}
  &=\frac{2\sqrt{\pi}\hbar}{mg}
      \sqrt{\mathcal{N}\frac{A+1}{A}}\,
      \frac{\bigl(\operatorname{Re}a_{\nbar A}\bigr)^{3/2}}
           {-\operatorname{Im}a_{\nbar A}}
      \nonumber\\
  &\propto
      \rho^{1/2}
      \left(\frac{A+1}{A}\right)^{1/2}
      A^{-0.0335},
    \label{eq:tau_ann_density}
\end{align}
where $\rho$ is the mass density and $\mathcal{N}\propto\rho/A$ has been used.
Thus, the variation among elements is governed mainly by the square root of the mass density, with only a weak residual dependence on the mass number.
For the elements listed in Table~\ref{table:annihilation_times}, the ratio $\tau_0/\sqrt{\rho}$ lies in the range $0.9$--$1.1\,\mathrm{s\,cm^{3/2}\,g^{-1/2}}$, consistent with this scaling.
Using the central values of the scattering-length parametrization in Ref.~\cite{Batty2001-hh},
we obtain $\tau_0\lesssim4\,\mathrm{s}$ for the materials considered here, with the largest value obtained for tungsten.

Fujioka and Ishii~\cite{fujioka2026} showed that the imaginary part of the antineutron--nucleus scattering length depends on the nuclear surface diffuseness.
A standard deviation of $0.037\,\mathrm{fm}$ was reported for the surface diffuseness parameters of two-parameter Fermi point-proton distributions for stable nuclei~\cite{Wu2025-gi}, suggesting that the imaginary part of the scattering length may also vary from nuclide to nuclide.
Direct measurements of low-energy antineutron--nucleus scattering cross sections proposed in Refs.~\cite{Filippi2025,Amsler:2930906} could help identify nuclides with particularly small values of $|\operatorname{Im}a_{\nbar A}|$.
Materials containing such nuclei may yield longer antineutron lifetimes when used for the walls of a storage bottle.

\subsection{Long-time behaviour of the cumulative annihilation probability}
Equation~\eqref{eq:P_nbar_infty} can be rewritten as
\begin{align}
  P_{\nbar}(\infty)=\frac{T^2}{\tau_\nnbar^2}\cfrac{1}{\left|1-\exp\left[-\left(\cfrac{1}{2\tau^\ann}+i\Omega_\text{eff}\right)T\right]\right|^2}.\label{eq:P_nbar_infty_2}
\end{align}
Here, $\Omega_\text{eff}\equiv 2\Delta E/\hbar-\Delta\varphi/T$ is the effective angular frequency governing the relative phase evolution between the neutron and antineutron components, accounting for both the energy splitting and the relative phase shift upon reflection. 
Yoshiki and Golub~\cite{Yoshiki1992-eh} already showed that, for neutrons bouncing on a horizontal floor, an applied magnetic field can compensate the relative phase shift acquired upon reflection.
When both $T/\tau^\ann\ll 1$ and $|\Omega_\text{eff}|T\ll 1$ (an extended quasi-free condition) are satisfied, Eq.~\eqref{eq:P_nbar_infty_2} can be approximated as
\begin{align}
  P_\nbar(\infty)\approx
  \left(\frac{2\tau^\ann}{\tau_\nnbar}\right)^2\frac{1}{1+[2\Omega_\text{eff}\tau^\ann]^2}\le \left(\frac{2\tau^\ann}{\tau_\nnbar}\right)^2,
\end{align}
where equality in the last inequality holds if  $\Omega_\text{eff}=0$.

Similarly, using $(1-R_\nbar^2)/T\approx-(\ln R_\nbar^2)/T=1/\tau^\ann$, we obtain an approximation of the limiting period-averaged annihilation rate  (Eq.~\eqref{eq:period_averaged_P_ann}):
\begin{align}
  \lim_{N\to \infty}\frac{\Delta P^\ann(NT)}{T}
  \approx \frac{4\tau^\ann}{\tau_\nnbar^2}\frac{1}{1+[2\Omega_\text{eff}\tau^\ann]^2}
  \le\frac{4\tau^\ann}{\tau_\nnbar^2}
  \leq\frac{4\tau_0}{\tau_\nnbar^2},
\end{align}
where the last inequality follows from Eq.~\eqref{eq:tau_ann_leq_tau_0}.
At a given $v_\perp$, the annihilation rate is largest when $\Omega_\text{eff}=0$.
Under this condition, it approaches $4\tau_0/\tau_\nnbar^2$ as $v_\perp\to0$.
Although both $\varphi_n$ and $\varphi_\nbar$ approach $-\pi$ as $v_\perp\to0$, $\Delta\varphi\to0$ alone does not ensure phase matching, or even the weaker condition $|2\Omega_\text{eff}\tau^\ann|\ll1$, because $T=2v_\perp/g$ also tends to zero.
To be precise, the inequality $P^\ann(t)\le 4\tau^\ann t/\tau_\nnbar^2$ does not hold in general beyond this approximation, whereas the bound $P^\ann(t)\le 4\tau_0t/\tau_\nnbar^2$ holds, as shown in the next section.

\section{Optimizing the shape of the storage bottle}\label{sec3}
We now extend the analysis to a closed, stationary storage bottle of an arbitrary shape.
We assume that all walls are made of the same homogeneous material and that reflections are specular.
Extending the present bound to diffuse reflection, as included in the simulations of Ref.~\cite{Serebrov2016-jf}, requires a separate analysis.
As shown in Appendix~\ref{sec:Appendix_A}, if the incident normal speed at every reflection is at most $v_{c,\nbar}$, the antineutron survival probability along a given trajectory satisfies
\begin{equation}
  S_\nbar(t) \leq C \exp\left(-\frac{t}{\tau_0}\right),
\end{equation}
where $C$ is a finite constant that may depend on the trajectory but is independent of $t$.
It follows that the asymptotic decay rate of the antineutron survival probability, when it exists, satisfies
\begin{equation}
    \lim_{t\to\infty} \frac{-\ln S_\nbar(t)}{t} \geq \frac{1}{\tau_0}.
\end{equation}
The corresponding asymptotic antineutron lifetime is therefore at most $\tau_0$.
For periodic reflections from a horizontal floor, this time approaches $\tau_0$ as $v_\perp\to0$, as discussed in Sec.~\ref{sec2}.

We now return to neutron--antineutron oscillations in the storage bottle.
For an initially pure neutron, Appendix~\ref{sec:Appendix_B} shows that, if the neutron speed remains below both $v_{c,n}$ and $v_{c,\nbar}$, the cumulative annihilation probability satisfies
\begin{equation}
  P^\ann(t) + \frac{2P_\nbar(t)}{1-\beta v_z(t)}
  < \frac{4\tau_0 t}{\tau_\nnbar^2} \qquad (t>0),
\end{equation}
where $v_z(t)$ is the vertical component of the velocity, taken to be positive upwards, and $\beta\equiv 1/(2g\tau_0)$.
Since the second term on the left-hand side is nonnegative, it follows that
\begin{equation}
  P^\ann(t) < \frac{4\tau_0 t}{\tau_\nnbar^2} \qquad (t>0).
\end{equation}
Thus, the time-averaged annihilation rate $P^\ann(t)/t$ is bounded above by $4\tau_0/\tau_\nnbar^2$ for every $t>0$.
For periodic reflections from a horizontal floor, the time-averaged annihilation rate and the rate averaged over one period converge to the same value at large $t$.
This limit approaches the bound as $v_\perp\to0$ when $\Omega_\text{eff}=0$.

The advantage of a horizontal floor follows from the balance of vertical momentum.
Over long times, reflections must supply enough upward impulse to compensate the downward impulse due to gravity. 
For a given incident normal speed, the antineutron loss per reflection is independent of wall orientation.
A horizontal floor, however, reverses the vertical momentum and thereby provides the maximum upward impulse required to balance gravity. 
On the other hand,  a reflection on a vertical side wall produces the same loss without contributing to the vertical momentum balance.

\section{Conclusion}\label{sec4}
We extended our semiclassical treatment of neutron--antineutron oscillations in a storage bottle from one-dimensional motion to two- and three-dimensional motion under gravity.
For a given wall material, the limiting period-averaged annihilation rate for UCNs bouncing on a horizontal floor approaches $4\tau_0/\tau_\nnbar^2$ as $v_\perp\to0$, provided that the phase-matching condition $\Omega_\text{eff}=2\Delta E/\hbar-\Delta\varphi/T=0$ is satisfied.
We showed that, under the stated assumptions, this value is a sharp upper bound on the time-averaged annihilation rate for any stationary storage bottle made of the same homogeneous wall material.

The time scale $\tau_0$ is therefore the key material parameter.
A promising wall material should combine a large $\tau_0$ with $U_n\simeq V_0$, which favours phase matching in the weak-absorption limit under a negligible residual magnetic field.

Using the antineutron--nucleus scattering-length parametrization of Batty \textit{et al.}~\cite{Batty2001-hh}, we estimated $\tau_0$ for candidate wall materials, as was done in Ref.~\cite{Nesvizhevsky2019-vw}, and gave $\tau_0\lesssim 4\,\mathrm{s}$ for the elements listed in Table~\ref{table:annihilation_times}.
Determination of the real and imaginary parts of the antineutron--nucleus scattering lengths using low-energy antineutron beams would be valuable for evaluating $\tau_0$ without relying on the antiprotonic-atom-based parametrization and for identifying the most promising wall materials.

The bound $4\tau_0t/\tau_\nnbar^{2}$ sets the maximum attainable annihilation probability per UCN.
Comparing numerical predictions for $P^\ann(t)$ with this bound provides a direct measure of how much can be gained by optimizing the bottle geometry and the stored UCN velocity distribution.

The bottle should have a flat, horizontal floor. 
Suitable shapes include an upright cylinder and a rectangular box.
The UCNs should strike the floor with a small normal speed $v_\perp$ so that $\tau^\ann$ remains close to $\tau_0$, as shown in Fig.~\ref{fig:tau-vperp}.
For example, in the weak-absorption limit, the quadratic approximation in Eq.~\eqref{eq:tau_ann_quadratic} gives $\tau^\ann/\tau_0\approx 0.875$ at $v_\perp=v_{c,\nbar}/2$.
Restricting the accepted normal speeds to $v_\perp<v_{c,\nbar}/2$ also relaxes the height requirement: a bottle height $H>v_{c,\nbar}^2/(8g)$ is sufficient to avoid ceiling reflections.
A small horizontal speed $v_\parallel$ reduces antineutron losses on the side walls by making reflections less frequent and limiting the normal speed at each side-wall reflection.

Placing the bottle above the source can reduce the vertical speeds of initially faster, upward-moving UCNs, but their horizontal speeds must still be sufficiently low to limit side-wall losses.
The velocity acceptance should balance the signal per stored UCN against the stored population to maximize the expected event yield for a given source distribution.

\appendix
\section{Asymptotic antineutron lifetime for arbitrary bottle shapes}\label{sec:Appendix_A}
For reflections from a horizontal floor, let $\tau_0$ be the limit of $\tau^{\ann}$ as the incident normal speed tends to zero (Sec.~\ref{sec:effective_annihilation_time}).
We show that $\tau_0$ bounds the asymptotic antineutron lifetime from above in a stationary bottle of arbitrary shape, provided that all walls are of the same homogeneous material and the incident normal speed at each reflection is at most $v_{c,\nbar}=\sqrt{2V_0/m}$.

Let $S_{\nbar}(t)$ be the survival probability against wall annihilation along a stored trajectory, with $S_{\nbar}(0)=1$.
If $t_j$ and $u_j$ are the time and incident normal speed of the $j$-th reflection, then
\begin{align}
  -\ln S_{\nbar}(t)=\sum_{0<t_j\le t}\mathcal R(u_j),
  \qquad \mathcal R(u)\equiv-\ln[R_{\nbar}(u)^2].
\end{align}
With $\beta\equiv\operatorname{Im}\sqrt{m/(2U_{\nbar})}=1/(2g\tau_0)$ (Eq.~\eqref{eq:tau0_def}), the loss per reflection
satisfies
\begin{align}
  \mathcal R(u)\ge 4\beta u=\frac{2u}{g\tau_0},
  \qquad 0\le u\le v_{c,\nbar},
  \label{eq:ineq_Rv}
\end{align}
as proved in Appendix~\ref{sec:Appendix_A1}.

Let $n_{z,j}$ be the vertical component of the unit wall normal directed into the vacuum.
A specular reflection changes the vertical velocity by $2u_j n_{z,j}$. 
Including gravity between reflections gives
\begin{align}
  gt+v_z(t)-v_z(0)
  =2\sum_{0<t_j\le t}u_j n_{z,j}
  \le 2\sum_{0<t_j\le t}u_j .
\end{align}
It follows from Eq.~\eqref{eq:ineq_Rv} that
\begin{align}
  -\ln S_{\nbar}(t)\ge
  \frac{1}{\tau_0}\left[t+\frac{v_z(t)-v_z(0)}{g}\right].
\end{align}
Since $v_z(t)$ is bounded on the stored trajectories considered here,
\begin{align}
  \liminf_{t\to\infty}\frac{-\ln S_{\nbar}(t)}{t}\ge\frac{1}{\tau_0}.
\end{align}
When the limit exists, the asymptotic antineutron lifetime defined by
$1/\tilde{\tau}^{\ann}\equiv\lim_{t\to\infty}[-\ln S_{\nbar}(t)]/t$ therefore satisfies $\tilde{\tau}^{\ann}\le\tau_0$.

The bound is sharp.
For reflections from a horizontal floor alone, the time between reflections is $T=2u/g$.
Since $\mathcal R(u)=4\beta u+\mathcal{O}(u^3)$ (Appendix~\ref{sec:Appendix_A1}),
\begin{align}
  \tilde{\tau}^{\ann}=\frac{T}{\mathcal R(u)}
  =\frac{2u}{g\mathcal R(u)}\longrightarrow\tau_0
  \qquad (u\to0).
\end{align}

\subsection{Proof of Eq.~\eqref{eq:ineq_Rv}}\label{sec:Appendix_A1}
With the notation of Sec.~\ref{sec:reflection_coefficients}, set $z=u\sqrt{m/(2U_{\nbar})}$ for $U_{\nbar}=V_0-iW_0$ with $V_0,\ W_0>0$.
Write $\arcsin z=a+ib$, taking the principal branches throughout.
Then $b\ge0$, and $r_{\nbar}=-\exp(2i\arcsin z)$ gives $\mathcal R(u)=4b$.
From $z=\sin(a+ib)$ and $\sqrt{1-z^2}=\cos(a+ib)$ we obtain
\begin{align}
  \beta u=\operatorname{Im}z
  =\cos a\,\sinh b
  =\operatorname{Re}\sqrt{1-z^2}\,\tanh b .
\end{align}
For $0\le E_\perp=mu^2/2\le V_0$,
\begin{align}
  |1-z^2|^2
  =\frac{(V_0-E_\perp)^2+W_0^2}{V_0^2+W_0^2}\le1 .
\end{align}
Hence $\operatorname{Re}\sqrt{1-z^2}\le |1-z^2|^{1/2}\le1$, and
\begin{align}
  \beta u\le\tanh b\le b .
  \label{eq:arcsin-tanh-bound}
\end{align}
This proves Eq.~\eqref{eq:ineq_Rv}. The inequality is strict for $u>0$, where $\tanh b<b$.
The expansion $\arcsin z=z+\mathcal{O}(z^3)$ gives $\mathcal R(u)=4\beta u+\mathcal{O}(u^3)$.

\section{An upper bound on the cumulative annihilation probability}
\label{sec:Appendix_B}
Consider an initially pure neutron in the bottle of Appendix~\ref{sec:Appendix_A}, with $|\bm v(t)|<\min(v_{c,n},v_{c,\nbar})$ along its trajectory.
Then
\begin{align}
  X(t)\equiv P^{\ann}(t)+\frac{2P_{\nbar}(t)}{1-\beta v_z(t)}
  <\frac{4\tau_0 t}{\tau_{\nnbar}^2}
  \qquad (t>0).
  \label{eq:Xt_limit}
\end{align}

\begin{proof}
The speed restriction ensures $1\pm\beta v_z(t)>0$, since
\begin{align}
  \beta^2 v_{c,\nbar}^2
  =\frac12\frac{V_0}{|U_{\nbar}|}
    \left(1-\frac{V_0}{|U_{\nbar}|}\right)\le\frac{1}{8}.
\end{align}
Between reflections, the Schr\"odinger equation
[Eqs.~(4) and (5) of Ref.~\cite{Fujioka2026-qp}] gives
\begin{align}
  \dot P_{\nbar}
  =\frac{2}{\tau_{\nnbar}}\operatorname{Im}(\psi_n\psi_{\nbar}^*)
  \le\frac{2}{\tau_{\nnbar}}\sqrt{P_{\nbar}},
\end{align}
where $|\psi_n|\le1$. With $y\equiv\sqrt{P_{\nbar}}/(1-\beta v_z)$, $\dot P^{\ann}=0$ and $\dot v_z=-g$ give
\begin{align}
  \dot X\le \frac{4y}{\tau_{\nnbar}}-\frac{y^2}{\tau_0}
  =\frac{4\tau_0}{\tau_{\nnbar}^2}
   -\frac{1}{\tau_0}\left(y-\frac{2\tau_0}{\tau_{\nnbar}}\right)^2
  \le\frac{4\tau_0}{\tau_{\nnbar}^2}.
  \label{eq:Xdot_ineq}
\end{align}

At a reflection, let $v_z^\pm\equiv v_z(t^\pm)$ denote the vertical velocities immediately before ($-$) and after ($+$) impact, and write $R_{\nbar}=R_{\nbar}(u)$.
The loss $\Delta P^{\ann}=-\Delta P_{\nbar}=(1-R_{\nbar}^2)P_{\nbar}(t^-)$ gives
\begin{align}
  \Delta X=
  \left[R_{\nbar}^2\frac{1+\beta v_z^+}{1-\beta v_z^+}
                 -\frac{1+\beta v_z^-}{1-\beta v_z^-}\right]
  P_{\nbar}(t^-)\le0,
  \label{eq:DeltaXdot_ineq}
\end{align}
where the sign follows from Appendix~\ref{sec:Appendix_B1}.
By Eqs.~\eqref{eq:Xdot_ineq} and \eqref{eq:DeltaXdot_ineq}, $4\tau_0 t/\tau_{\nnbar}^2-X(t)$ is nondecreasing.
For an initially pure neutron, $X(0)=\dot X(0^+)=0$.
The difference thus has a positive initial right derivative and is strictly positive for every $t>0$.
\end{proof}

\subsection{The reflection inequality}
\label{sec:Appendix_B1}

By Eq.~\eqref{eq:arcsin-tanh-bound},
\begin{align}
  R_{\nbar}=e^{-2b}
  =\frac{1-\tanh b}{1+\tanh b}
  \le\frac{1-\beta u}{1+\beta u}.
\end{align}
To prove Eq.~\eqref{eq:DeltaXdot_ineq}, it suffices to show that
\begin{align}
  \left(\frac{1-\beta u}{1+\beta u}\right)^2
  \frac{1+\beta v_z^+}{1-\beta v_z^+}
  \le\frac{1+\beta v_z^-}{1-\beta v_z^-}.
  \label{eq:B_to_be_proved}
\end{align}
Let $\bm v_t$ be the tangential velocity and $\bm n$ the unit wall normal directed into the vacuum.
Specular reflection gives
\begin{align}
  \bm v^\pm=\bm v_t\pm u\bm n,
  \qquad v_z^\pm=v_{t,z}\pm u n_z.
  \label{eq:v_z_tpm}
\end{align}
For $u>0$, substitution into Eq.~\eqref{eq:B_to_be_proved} and multiplication by the positive denominators give the equivalent inequality
\begin{align}
  \beta^2 v_{t,z}^2\le(1-n_z)(1-\beta^2u^2 n_z).
\end{align}
Since $v_{t,z}=\bm v_t\cdot(\bm e_z-n_z\bm n)$ with $\bm e_z$ the unit vector pointing vertically upward, the Cauchy--Schwarz inequality gives $v_{t,z}^2\le(1-n_z^2)|\bm v_t|^2$.
Thus
\begin{align}
  \beta^2 v_{t,z}^2
  \le\frac{1-n_z^2}{8}
  \le\frac{1-n_z}{4}
  \le(1-n_z)(1-\beta^2u^2 n_z),
\end{align}
where the last step uses $\beta^2u^2\le1/8$ and $-1\le n_z\le1$.
For $u=0$, Eq.~\eqref{eq:B_to_be_proved} holds with equality.

\section*{Acknowledgements}
This work was supported by Yamada Science Foundation and JSPS KAKENHI Grant Number JP26K00721.
T.H.~acknowledges the support of the JST FOREST Program (Grant No.~JPMJFR2237).

\let\doi\relax


\bibliographystyle{ptephy}
\bibliography{reference}

\end{document}